# Ultrafast Higgs and Goldstone Dynamics in 2D Ferroelectric $In_2Se_3$

Yu-Ting Huang[1], Nian-Ke Chen[1,*], Ming-Yu Ma[1], Bai-Qian Wang[1], Xian-Bin Li[1,†], and Shengbai Zhang[2,‡]

*[1]State Key Laboratory of Integrated Optoelectronics, College of Electronic Science and Engineering, College of Integrated Circuits, Jilin University, Changchun 130012, China*

*[2]Department of Physics, Applied Physics, and Astronomy, Rensselaer Polytechnic Institute, Troy, New York 12180, USA*

The Mexican-hat potential energy surface (PES), a paradigmatic model for spontaneous symmetry breaking, governs fundamental physics across vast scales from the cosmological inflation to the emergence of Higgs and Goldstone bosons. In condensed matter physics, this energy landscape underpins macroscopic ordered states such as superfluidity, superconductivity, and Bose-Einstein condensation. The Mexican-hat PES has also been identified in two-dimensional (2D) ferroelectric β-$In_2Se_3$. However, how does it dictate phase transition and ferroelectricity remain elusive. Here, we unveil an ultrafast disorder-to-order phase transition in 2D β-$In_2Se_3$ driven by optical excitation. Characterized by azimuthal Goldstone and radial Higgs modes intrinsic to the PES, the initial state is an entropy-stabilized disordered phase with broken centrosymmetry. Upon excitation, the PES rapidly collapses into a single-well one, thereby restoring the centrosymmetry on a femtosecond timescale. Such a transformation provides a solid-state analog to electroweak symmetry restoration, mapping onto the early universe where the primordial thermal bath quenches the Higgs potential to reestablish continuous symmetry. Our work thus not only reveals a little-known phase transition in solid-state system but also provides insights into controlling 2D ferroelectrics from the perspective of Higgs and Goldstone physics.

*Introduction*—Energy landscape defines physics. The well-known examples are energy minimum (stable or metastable), energy maximum (unstable), and saddle point (transition state). There is, however, yet another less-known energy landscape, termed the Mexican-hat. It is centered at an energy maximum, which is usually a symmetry point, encircled by nearly degenerate energy minimums of lower symmetry. Broadly speaking, such a spontaneous symmetry breaking process, often in one but also in two dimensions (2D), is known as the Jahn-Teller distortion and is responsible for low-symmetry point defect structures, as well as for ferroelectrics.

In particle physics, such a Mexican-hat energy landscape carries special importance as it leads to the mysterious Higgs and associated Goldstone bosons. Often, a complex order parameter $\alpha e^{i\theta}$ is assigned in which $\alpha$ measures the radial motion from the center (Higgs modes) and $\theta$ measures the circumferential motion (Goldstone modes) and its configurational entropy of $U(1)$ symmetry. They are important in the Standard Model to interpretate the evolution of early universe [1]. These exotic boson particles also find their way as the Higgs and Goldstone modes in condensed matter physics such as the Bose-Einstein condensation in liquid and supersolid phases of helium, in cold atoms, as well as in superconductivity [2-4].

Recently, theory and experiment have indicated that Mexican-hat potential energy surface (PES) is a unique property of 2D $In_2Se_3$ [5-8]. A rich polymorphism makes the $In_2Se_3$, 2D or layered, an ideal platform for studying phase transitions [9,10]. Among its polymorphs, the α phase is a well-established 2D ferroelectric characterized by robust polarization down to the monolayer limit [11]. In contrast, the centrosymmetric paraelectric β phase, in which the middle-layer Se [Se(*m*)] atoms sit in a high-symmetry position, is energetically unstable, as it corresponds to the top of the Mexican hat [5]. Usually, transitions among different phases are thermally driven which, due to their incoherent nature, are inherently limited by slow kinetics. This is especially true for disorder-to-order transition due to required reduction in entropy [9]. Recently, coherent light sources such as lasers have been widely used to probe atomic configurations, as well as non-thermal phase transitions [12]. A question arises as to how the Mexican-hat PES in 2D $In_2Se_3$ would alter the phase transition process.

In this paper, we perform real-time time-dependent density functional theory (rt-TDDFT) study of ultrafast disorder-to-order phase transition in 2D β-$In_2Se_3$ via laser excitation with the aim of manipulating ferroelectrics. We find that such a phase transition takes place at an unprecedentedly fast speed, to happen within just hundreds of femtoseconds. This can be contrasted to the disorder-to-order transition in ordinary semiconductors of at least several nanoseconds. To understand, we draw an analogy with elemental particle physics, as they share the same Mexican-hat energy landscape and hence the same physics. We map $\alpha$ by $p$ (proportional to the magnitude of polarization $\vec{p}$) and $\theta$ by $\theta_p$ (the phase angle) and show that an excitation $\eta$ systematically reshapes the Mexican-hat PES reduces the configuration space of $p$. Just as the primordial thermal bath quenches the Higgs potential in the early universe, there exists a critical $\eta_C$ beyond which the Mexican-hat PES collapses into a single-well one which effectively quenching the Higgs/Goldstone modes of $In_2Se_3$; consequently, the phase transition becomes a spontaneous down-hill process and is hence ultrafast. The observed Higgs and Goldstone dynamics under electronic excitation also confirm that the transition mechanism is universal, applicable to any system governed by a Mexican-hat energy landscape, regardless of its physical origin.

*Contact author: chennianke@jlu.edu.cn
†Contact author: lixianbin@jlu.edu.cn
‡Contact author: zhangs9@rpi.edu

*Method*—Static PES calculations for the ground and excited states were performed using the Vienna Ab initio Simulation Package [13]. The projector-augmented wave (PAW) pseudopotentials and the Perdew-Burke-Ernzerhof (PBE) exchange-correlation functional were employed [14,15]. All molecular dynamics (MD) simulations were carried out using the PWmat package with the PBE exchange-correlation functional and optimized norm-conserving Vanderbilt pseudopotential [16,17]. Ground state MD simulations at 200 K were performed using the canonical (NVT) ensemble [18], while the rt-TDDFT calculations were conducted in the microcanonical (NVE) ensemble. To simulate the effect of ultrafast laser excitation, a time dependent **A** field was employed in reciprocal space using a Gaussian-type vector potential. A vacuum layer of 20 Å was applied along the c-axis to eliminate interactions between periodic images. Further details regarding the calculations are provided in Note S1 and Figs. S1-2 in the Supplementary Material [19].

2D $In_2Se_3$ has attracted much attention due to its rich polymorphism, which gives rise to a variety of physical properties, including ferroelectricity, semiconductivity, and charge density wave [20,21]. Recent studies on its low-dimensional ferroelectricity reveal a richer structural diversity in the β-phase family [8,21,22]. As shown in Fig. 1(a), the monolayer centrosymmetric β-$In_2Se_3$ ($\beta_C$) features a five-layer Se-In-Se-In-Se sequence. Specifically, the middle-layer Se [Se(*m*)] atom is located at the inversion center, coordinating with three top-layer In [In(*t*)] and three bottom-layer In [In(*b*)] atoms to form a regular octahedral geometry. The top view of the central In(*t*)-Se(*m*)-In(*b*) trilayer highlighted in Fig. 1(b) demonstrates the paraelectricity of the $\beta_C$ phase. However, previous studies indicate that Se(*m*) atom is governed by a unique Mexican-hat PES [5]. As schematically shown in Fig. 1(c), the centrosymmetric configuration ($\beta_C$ phase) corresponds to the unstable energy maximum point ***A***. Consequently, the Se(*m*) atoms will undergo a spontaneous off-center distortion into the brim of the Mexican-hat PES, while simultaneously inducing local polarization. Given that the motions of Se(*m*) atom at the brim is dominated by radial offset and circumferential rotation, we define a complex order parameter $\mathcal{P} = pe^{i\theta_p}$. Here, amplitude $p$ denotes the magnitude of the local radial displacement (proportional to local polarization strength), and angle $\theta_p$ signifies the azimuthal position of the Se(*m*) along the potential brim. Notably, due to lattice symmetry, the brim of the Mexican-hat PES is not exactly flat but features 12 nearly degenerate energy minima [5]. The azimuthal barriers are, however, less than 1 meV/atom, which is shallow enough to consider the angular motion at finite temperatures free motion along the brim (see Fig. S3 [19]). Ultimately, these local distortions manifest as a rich polymorphism, stabilizing metastable states like the ferroelectric, anti-ferroelectric, and chiral Star-of-David phases [21].

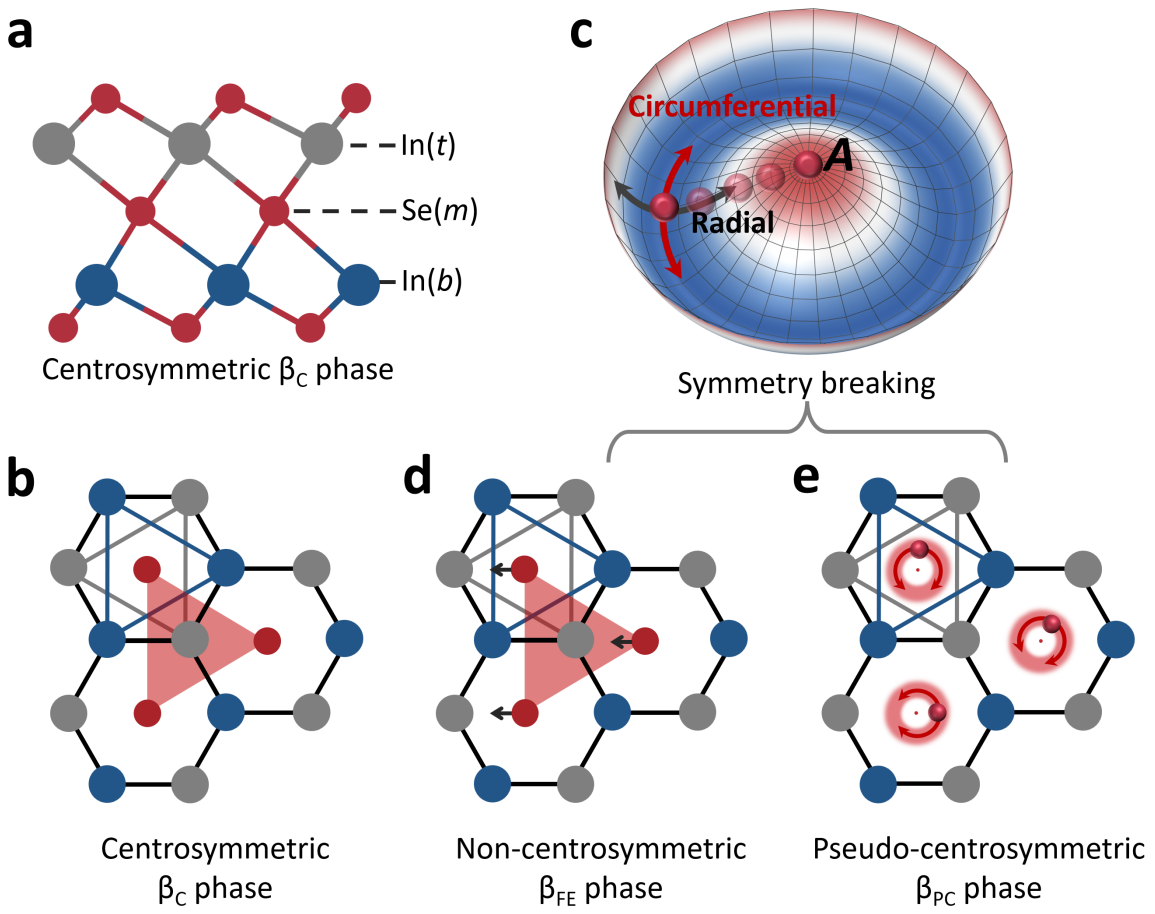

FIG 1. Mexican-hat potential energy surface (PES) and spontaneous symmetry breaking in 2D β-$In_2Se_3$. (a) Schematic diagram of the atomic structure of centrosymmetric 2D β-$In_2Se_3$ ($\beta_C$ phase), highlighting the middle Se(*m*), the top layer In(*t*), and the bottom layer In(*b*). (b) Top view of the In(*t*)-Se(*m*)-In(*b*) trilayer in (a), illustrating the centrosymmetry of the paraelectricity phase. (c) Schematic Mexican-hat PES of the Se(*m*) atom, centrosymmetric ***A*** site represents the unstable energy maximum and the energy minima are located along the brim. (d-e) Two representative phases arising from spontaneous symmetry breaking. (d) Ferroelectric $\beta_{FE}$ phase with all Se(*m*) atoms uniformly occupying the equivalent energy minimum. (e) Pseudo-centrosymmetric paraelectric $\beta_{PC}$ phase arising from the randomized distribution Se(*m*) along the brim minima. Full atomic structures are shown in Fig. S4 [19].

Among the various phases, two are particularly important as they capture the radial and circumferential Se(*m*) motions. The first one is the ferroelectric $\beta_{FE}$ phase, characterized by long-range phase coherence whereas all Se(*m*) atoms share the same $\theta_p$ and $p$, manifesting as a collective radial displacement from the high-symmetry center ***A***. As shown in Fig. 1(d), this coherent distortion breaks the centrosymmetry of the In(*t*)-Se(*m*)-In(*b*) trilayer, leading to the emergence of in-plane ferroelectricity. The second one, in contrast, exemplifies the random circumferential motions of Se(*m*) along the brim, characterized by a random $\theta_p$ at a fixed $p$. The lack of phase coherence results in an ensemble-averaged Se(*m*) position that coincides with the high-symmetry center ***A***, yielding a statistically pseudo-centrosymmetric ($\beta_{PC}$) paraelectric phase [5].

*Contact author: chennianke@jlu.edu.cn
†Contact author: lixianbin@jlu.edu.cn
‡Contact author: zhangs9@rpi.edu

Given that these β phases are defined by the radial and azimuthal components of the order parameter $\mathcal{P}$, an external field that alters $p$ or $\theta_p$ can drive a phase transition, thereby modulating ferroelectricity. For example, a coherent light source such as an ultrafast laser may be used for this purpose. Here, we perform rt-TDDFT MD calculations to simulate this effect, elucidating how the Mexican-hat PES affects the structural transitions of 2D $\beta$-$In_2Se_3$.

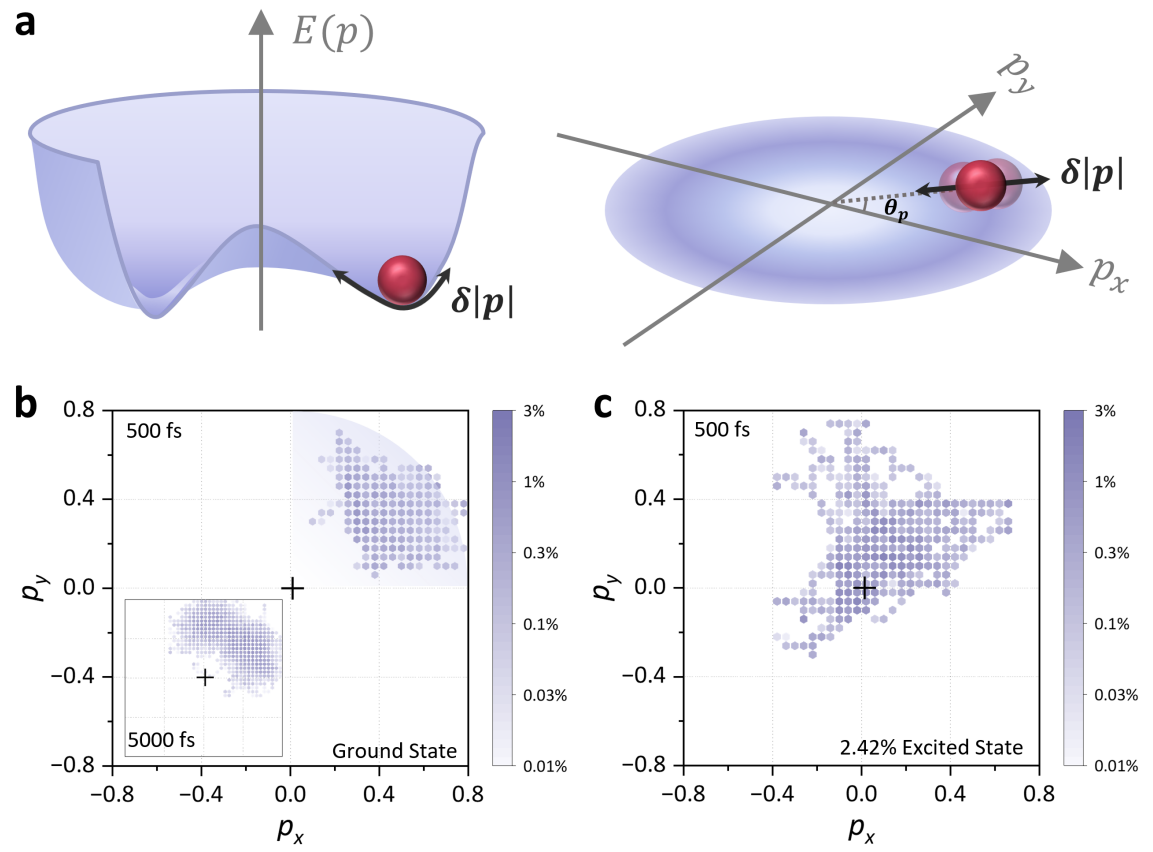

FIG 2. Ultrafast excitation-induced coherent modulation of order-parameter $p$ in 2D $\beta_{FE}$-$In_2Se_3$. (a) Schematic illustration of the radial oscillation of Se(*m*) on the Mexican-hat PES, characterized by a radial modulation $\delta|p|$ at a fixed $\theta_p$. (b, c) In-plane probability distribution of Se(*m*) atoms relative to the high-symmetry center ***A***, captured during (b) a 500-fs ground-state MD at 200 K and the (c) laser-induced 2.42% electronic excitation state rt-TDDFT simulation. Inset in (b) shows the result of an extended 5-ps ground-state simulation at 200 K using a 1-fs timestep.

As shown in Fig. 2a, $p$ characterizes the pure radial displacement of Se(*m*) within its potential well. To decouple the radial motions from the circumferential ones, we start from the $\beta_{FE}$ phase at a relatively low temperature, where dipole-dipole interactions can significantly suppress these random circumferential motions at relevant time scales. Figure 2b shows the result of a 500-fs MD simulation at 200 K of 2D $\beta_{FE}$-$In_2Se_3$ (absent of optical excitation). As evidenced by the in-plane statistical distribution, thermal fluctuation of $\theta_p$ is limited to the light purple fan-shaped region with a narrow range of $\frac{\pi}{2}$, rather than ergodically traversing the entire $2\pi$ space. Inset of Fig. 2b shows the distribution of Se(*m*) during an extended 5-ps MD simulation. Although the range of $\theta_p$ broadens slightly over the longer timescales, the system maintains phase coherence.

Next, we investigate laser excitation-induced modulation of $p$ using rt-TDDFT. Figure 2c shows that, under 2.42% electronic excitation induced by laser (a maximum excited-state occupation of 2.42%), the in-plane distribution of Se(*m*) shifts towards the origin, indicating the restoration of centrosymmetry. Figure S5 shows the ensemble-averaged projected components of the order parameter $\mathcal{P}$ exhibit an in-phase reduction over time, signifying the contraction of $p$.This real-time migration of Se(*m*) from off-center sites back to the centrosymmetric ***A*** site is clearly captured in Supplementary Movie 1. In other words, ultrafast laser excitation drives the ferroelectric-to-paraelectric ($\beta_{FE}$-to-$\beta_C$) transition via a coherent suppression of $p$.

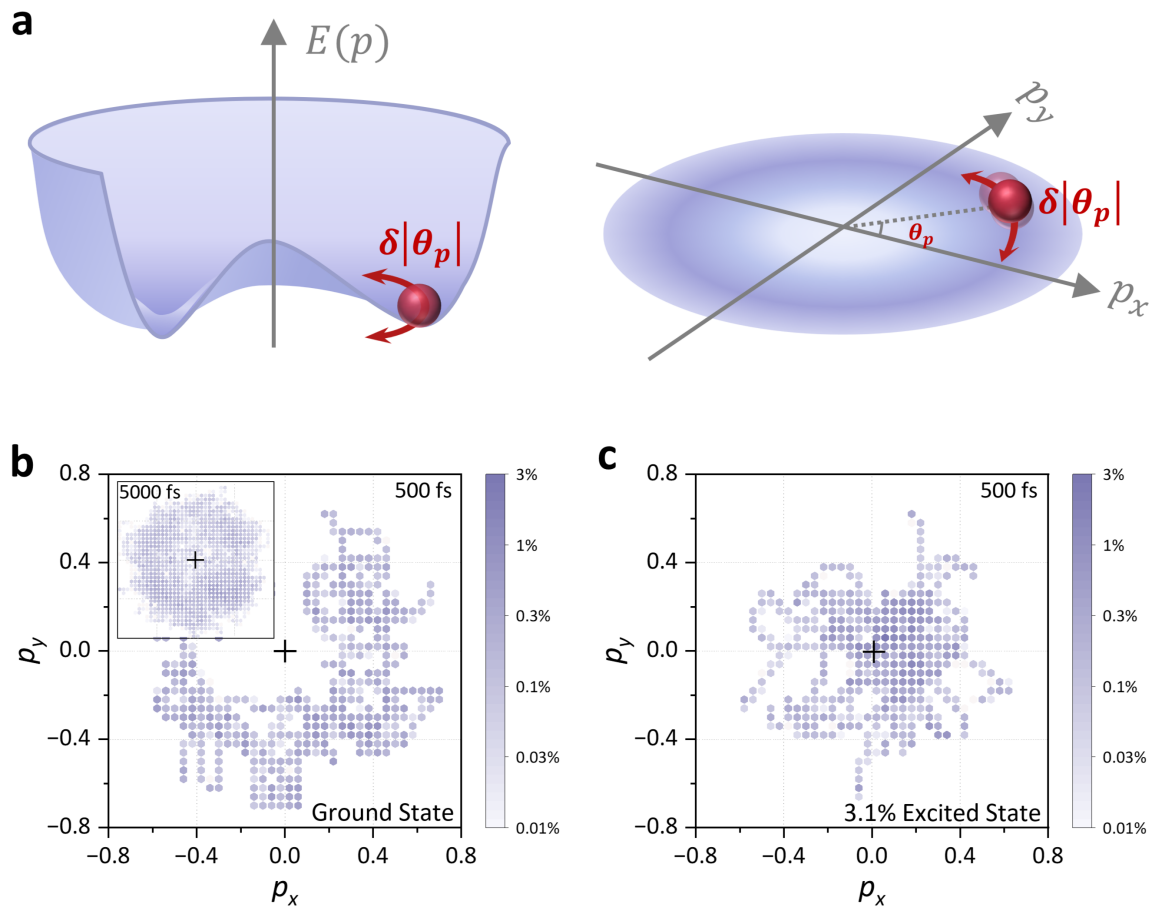

FIG 3. Ultrafast excitation-induced centrosymmetry restoration in 2D $\beta_{PC}$-$In_2Se_3$. (a) Schematic illustration of the azimuthal phase rotation of Se(*m*) atom on the brim of the Mexican-hat PES, characterized by a phase modulation $\delta|\theta_p|$ at fixed $p$. (b, c) In-plane probability distribution of Se(*m*) atoms relative to the high-symmetry center ***A***, derived from the 500-fs (b) ground-state MD simulation at 200 K and the (c) laser-induced 3.1% electronic excitation state rt-TDDFT simulation. Inset in (b) shows the result of an extended 5-ps ground-state simulation at 200 K using a 1-fs timestep.

Having demonstrated the effects of laser excitation on $p$, we now consider the effects on $\theta_p$. As an intrinsic quantity to the Mexican-hat PES, $\theta_p$ measures the accessible configuration space of Se(*m*) and dictates the structural diversity of the β-phase family. As shown in Fig. 3(a), the circumferential motion of Se(*m*) along the brim corresponds to a phase-angle fluctuation $\delta|\theta_p|$. Hence, the pseudo-centrosymmetric $\beta_{PC}$ phase, featuring quasi-free circumferential Se(*m*) motions, provides a platform to investigate the effect of excitation on $\theta_p$. Figure 3b shows the in-plane probability distribution of Se(*m*) during the 500-fs MD simulations at 200 K (absent of any optical excitation). The distribution exhibits an annular shape centered at the high-symmetry point ***A***, in consistence with the topology of the brim of Mexican-hat PES. An extended 5-ps MD result (Fig. 3b inset) shows a broadened spatial distribution of Se(*m*). Here, prolonged thermal excitation yields a finite probability at point ***A***, which is however still significantly lower than those at the brim. The random $\theta_p$ breaks long-range phase coherence, giving rise to the disorder $\beta_{PC}$ phase.

*Contact author: chennianke@jlu.edu.cn
†Contact author: lixianbin@jlu.edu.cn
‡Contact author: zhangs9@rpi.edu

Next, we employ rt-TDDFT to simulate ultrafast laser-induced $\theta_p$ modulation, elucidating how the Mexican-hat PES dictates phase transitions. Figure 3c shows that, unlike the vanishing probability at the high-symmetry point ***A*** in the ground state, laser-induced 3.1% electronic excitation (a maximum excited-state occupation of 3.1%) gives rise to a significant Se(*m*) probability at ***A***, signaling rapid centrosymmetry restoration of 2D $In_2Se_3$. Supplementary Movie 2 compares the real-time trajectories of Se(*m*) in the ground and 3.1% excited states, clearly capturing the displacement of Se(*m*) from off-center sites back to the ***A*** site.

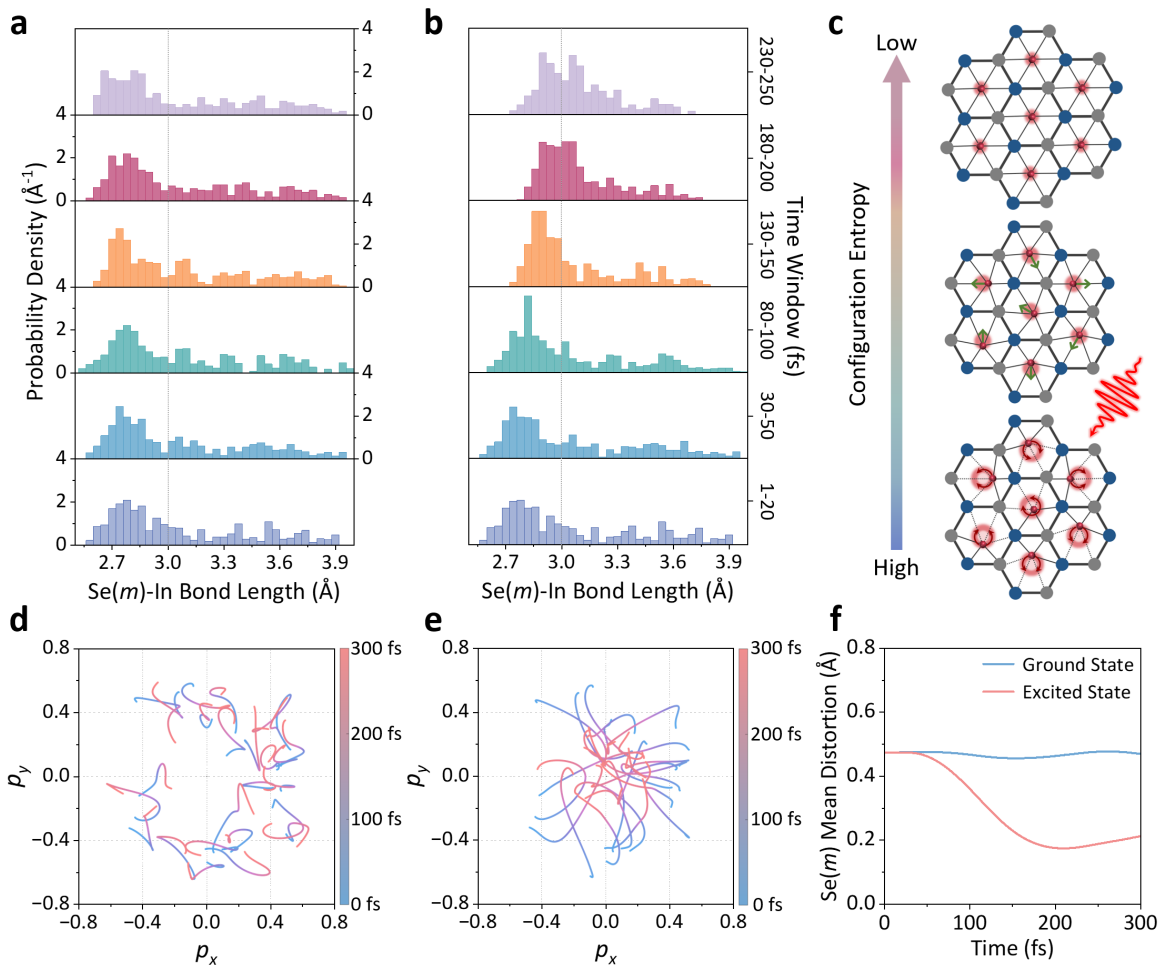

FIG 4. Structure evolution of 2D $\beta_{PC}$-$In_2Se_3$ under ultrafast laser excitation. (a-b) Temporal evolution of Se(*m*)–In(*t* or *b*) bond-length distribution in the (a) ground and (b) 3.1% excited states across the time windows labeled on the right axis of (b), with both panels sharing the same probability density scale on vertical axis of (a). The gray line marks the 3 Å bond length of the centrosymmetric $\beta_C$ phase. (c) Schematic illustration of the structural and configuration space evolution for Se(*m*) atoms under ultrafast laser excitation. (d-e) Time-resolved trajectories of Se(*m*) atoms during (d) ground and (e) 3.1 % excited states MD simulations. (f) Time evolution of the mean Se(*m*) distortion relative to centrosymmetric site.

To further elucidate the correlation between the order parameter and phase transitions, we compare the structural evolution of 2D $\beta_{PC}$-$In_2Se_3$ between the equilibrium ground state and the 3.1% excited state. The Se(*m*)-In(*t* or *b*) bond length serves as a criterion for structural distortion. When a Se(*m*) atom is at high-symmetry point ***A***, the six Se(*m*)-In(*t* or *b*) bonds are equal in length of 3 Å. However, as the Se(*m*) atom moves toward the Mexican-hat brim, six bonds split into four shorter and two longer ones, ranging from 2.7 to 3.5 Å. As illustrated in Fig. 4a, the ground-state bond-length distribution maintains a prominent peak at 2.7-2.9 Å and a smaller secondary peak at 3.4-3.6 Å throughout the 250-fs simulation, confirming Se(*m*) atoms are stably distributed within the brim. In contrast, the peak in Fig. 4b exhibits a pronounced shift towards 3.0 Å and stabilizes by 180 fs in the 3.1% excited state, indicating the transition from a distorted phase to a high-symmetry phase.

Figure 4d shows the time-resolved trajectories of Se(*m*) atoms in the ground state, which further reveal that Se(*m*) atoms are not localized at fixed sites but instead ergodically sample the Mexican-hat brim, resulting in a disordered $\theta_p$. However, upon ultrafast excitation, Se(*m*) atoms collectively converge toward their respective centrosymmetric ***A*** sites (Fig. 4e). The time evolution of the mean distortion of Se(*m*) atoms in Fig. 4f also shows that the ground-state atoms consistently maintain a significant offset of 0.47 Å from the ***A*** site, whereas the ultrafast excitation reduces this offset to 0.2 Å. Consequently, the structural evolution under ultrafast excitation can be fully captured by the dynamics of the order parameter $\mathcal{P} = pe^{i\theta_p}$ as shown in Fig. 4c. In the ground state (bottom schematic), the finite $p$ and randomly fluctuating $\theta_p$ enable Se(*m*) to ergodically explore the continuous configuration space, sustaining high configurational entropy. Upon ultrafast excitation, however, $p$ is suppressed, while $\theta_p$ is locked (middle schematic). This cooperative collapse of order parameters drastically restricts the accessible configuration space, leading to a substantial entropy reduction and thereby triggering the ultrafast disorder-to-order crystalline phase transition from the pseudo-centrosymmetric $\beta_{PC}$ phase to the centrosymmetric $\beta_C$ phase (top schematic).

A fundamental question remains unanswered: namely, what is the physical origin of this counterintuitive ultrafast disorder-to-order phase transition? Indeed, thermal effects of ultrafast laser can drive structural ordering. However, such processes are constrained by slow kinetics, exemplified by the nanosecond-scale crystallization of phase-change materials like $Ge_2Sb_2Te_5$ [23]. While displacive excitation of coherent phonons is known to induce ultrafast solid-to-solid phase transitions [24], the initial $\beta_{PC}$ phase here is microscopically disordered, characterized by the random $\theta_p$. Therefore, it remains to be elucidated how a coherent light source couples with such a spatially disordered phase.

*Contact author: chennianke@jlu.edu.cn
†Contact author: lixianbin@jlu.edu.cn
‡Contact author: zhangs9@rpi.edu

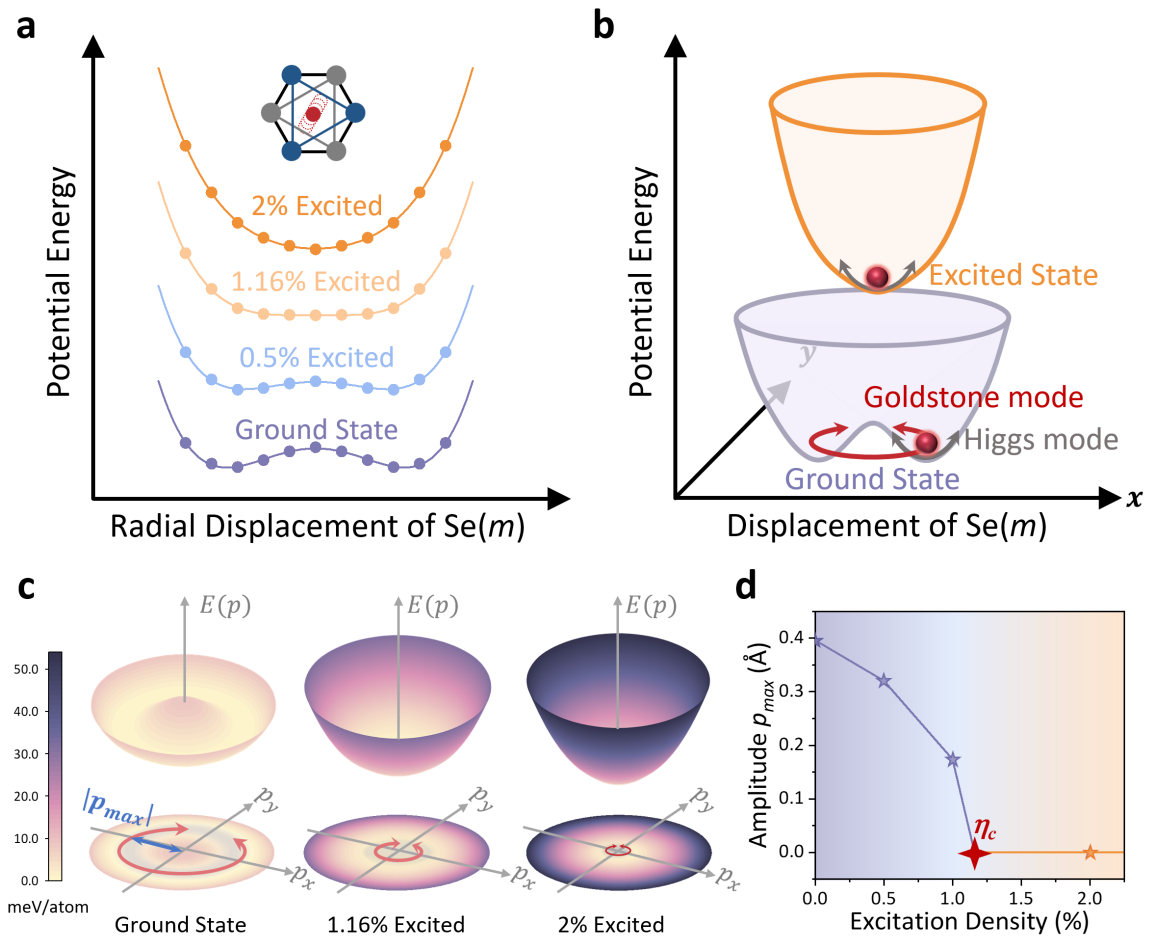

FIG 5. PES analyses under laser-induced electronic excitation. (a) 1D PESs of the Se(*m*) along the in-plane diagonal (shown in the inset) for the ground and electronic excitation states. (b) Schematic illustration of topological change of the PES from a Mexican hat to a single well after excitation. (c) 2D PESs at different excitation densities obtained by sampling the in-plane Se(*m*) displacements, quantitatively capturing the transformation from a Mexican-hat to a single-well shape. (d) Evolution of the maximum amplitude $p$ ($p_{max}$) as a function of electronic excitation density $\eta$.

To understand the origin of this ultrafast structural transition, we performed PES analyses for the ground and electronic excitation states, as ultrafast laser excitation alters electron occupation numbers. Given that the Mexican-hat PES is nearly flat at its brim (Fig. S3), it can be fully characterized by its profile along the in-plane diagonal direction, as indicated by the atomic positions (in red) in the inset of Fig. 5a. For the ground state, the PES of Se(*m*) exhibits a typical double-well shape, with two energy minima symmetrically located at a distance 0.39 Å away from ***A*** site, separated by an 8 meV/atom energy barrier. Upon excitation, the two minima gradually shrink towards ***A*** site and the energy barrier decreases with increasing excitation density. The energy barrier vanishes entirely at a critical excitation density of 1.16%, beyond which the PES becomes a single well. This 1D evolution hints for a transition of the 2D PES from a Mexican-hat to a single well, as schematically shown in Fig. 5b.

To further elucidate the energy landscape governing the atomic dynamics and structural evolution, we perform 2D PES calculations for monolayer $\beta$-$In_2Se_3$ (shown in Fig. 5c). For the ground state, the flat brim and the relatively low energy barrier at the centrosymmetric site enable Se(*m*) atoms to ergodically traverse the circular configuration space defined by $p_{max}$ (radial distance from centrosymmetric site to energy minima) at finite temperature, cf. MD results of the high-entropy $\beta_{PC}$ phase in Fig. 3b. Conversely, upon excitation, the PES brim contracts radially toward centrosymmetric site, accompanied by the decay of $p_{max}$. As summarized in Fig. 5d, $p_{max}$ decreases continuously with increasing excitation density $\eta$ and vanishes at a critical threshold of $\eta_c$ = 1.16%. The continuous evolution of $p_{max}$ follows the Landau second-order phase transition [25], where the PES can be described by $E(p) = E_0 + \alpha p^2 + \beta p^4$. The quadratic coefficient $\alpha$ continuously changes from negative to positive with increasing $\eta$, as discussed in Note S2 and Figs. S6-S7 in the Supplementary Material [19].

The Mexican-hat PES serves as a condensed-matter analog to the Higgs potential in particle physics, both being governed by the same fundamental principle, namely, spontaneous symmetry breaking. In the Standard Model, the Mexican-hat Higgs potential gives rise to both Higgs and Goldstone bosons, which effectively map onto the radial and azimuthal degrees of freedoms of the Se(*m*) atoms, namely their Higgs and Goldstone modes as schematically shown in Fig. 5b.

This unique Mexican-hat PES fundamentally dictates the rich polymorphism and local polarization of the $\beta$-$In_2Se_3$ family. The interplay between Higgs and Goldstone bosons under excitation has been well documented in the standard model, which may offer a mechanism for the random-to-ordered structural phase transition unveiled by our rt-TDDFT MD. For instance, the laser-induced reshaping of the Mexican-hat PES in 2D $In_2Se_3$ represents a physical analogy to the electroweak symmetry restoration in the Standard Model. As illustrated by the PES comparison in Note S3 and Fig. S8 in the Supplementary Material [19], just as the thermal bath in the early universe modulates the quadratic coefficient of Higgs potential to restore the $SU(2) \times U(1)$ symmetry [26,27], the ultrafast laser excitation here effectively forces the Se(*m*) PES from having the Mexican-hat landscape to a single-well one. This entropy-reduction process triggers the disorder-to-order phase transition of 2D $\beta_{PC}$-$In_2Se_3$ within the timescale of hundreds of femtoseconds. A detailed analysis of the quantification of configuration

*Contact author: chennianke@jlu.edu.cn
†Contact author: lixianbin@jlu.edu.cn
‡Contact author: zhangs9@rpi.edu

entropy is presented in Note S4 and Figs. S9-S10 in the Supplementary Material [19].

*Conclusion*—Through rt-TDDFT MD simulations, a counterintuitive, ultrafast disorder-to-order phase transition in 2D $\beta$-$In_2Se_3$ induced by ultrafast excitation is revealed. Distinct from conventional thermally driven processes (limited to slow kinetics), this transition is fundamentally governed by the unique Mexican-hat PES. In the ground state, $\beta$-$In_2Se_3$ is a disordered phase dominated by the Goldstone mode, defined by its finite polarization amplitude $p$ and randomized phase angle $\theta_p$. Upon ultrafast excitation, the PES undergoes a transition from the Mexican hat to a single well, accompanied by the decay of $p$, the quenching of $\theta_p$, and the catastrophic collapse of the Se(*m*) configuration space, thereby trigging the formation of the ordered phase on a timescale of only hundreds of femtoseconds. Such a transition serves as a condensed-matter analog to the symmetry restoration in particle physics, where the laser-induced shrinking and disappearance of the Mexican-hat PES resembles the Higgs potential collapse. Our work not only opens an unconventional pathway for ultrafast phase transitions in systems with Mexican-hat PES but also provides profound insights into controlling 2D ferroelectric transitions by ultrafast laser means via the Higgs/Goldstone physics. A solid-state analog of the latter may also allow probing the generic system by solid-state means not necessarily available at present in particle physics.

*Acknowledgments*—We thank Prof. YuanChang Li for helpful discussions. This work was supported by the National Key Research and Development Program of China (Grant No. 2024YFA1208701), the National Natural Science Foundation of China (Grants No. 12504075, 12674010 and 12274172), and the Science and Technology Development Plan Project of Jilin Province (Grant No. 20260602017RC). High-Performance Computing Center (HPCC) at Jilin University is also acknowledged.

*Contact author: chennianke@jlu.edu.cn
†Contact author: lixianbin@jlu.edu.cn
‡Contact author: zhangs9@rpi.edu

*Contact author: chennianke@jlu.edu.cn
†Contact author: lixianbin@jlu.edu.cn
‡Contact author: zhangs9@rpi.edu